\pdfoutput=1
\documentclass[a4paper,11pt]{article}
\usepackage[T1]{fontenc}
\usepackage{lmodern}
\usepackage{jheppub}
\usepackage{bm,booktabs,graphicx}

\newcommand{\dd}{\mathrm{d}}
\newcommand{\cN}{\mathcal N}
\newcommand{\cP}{\mathcal P}

\title{Absorption of impulsive gravitational fronts by matter and by black holes}
\author[a]{Mostafa `Neo' Mohsenvand}
\affiliation[a]{Massachusetts Institute of Technology,\\ Cambridge, Massachusetts 02139, U.S.A.}
\emailAdd{mmv@mit.edu}

\abstract{An impulsive plane-fronted gravitational wave, the shock wave of a massless particle or of a body
boosted to the speed of light, leaves in a body in equilibrium an energy fixed by the null energy that crosses its front. We
prove this for minimally coupled test matter, to all orders in the strength of the wave. The formula has three
consequences. First, the cross-section of any such body for gravitational waves obeys a sum rule, the counterpart
of the Thomas--Reiche--Kuhn rule for light, and a bound set by its mass and its size. Second, the energies left
by fronts of successive multipole degree are moments of a non-negative measure when the averaged null energy
condition holds, and so obey a chain of inequalities. Schwarzschild and Kerr black holes break it, and so do
absorbing surfaces in flat space. Third, in the probe limit the same sums give the energy that a Schwarzschild black hole
absorbs from a passing body of large Lorentz factor, whatever the ratio of the light-crossing time of the hole
to the duration of the tide. At each order in Newton's constant this is the term that grows fastest with the
Lorentz factor. The known law, of seventh order, is exceeded by a factor that reaches 59, and the first
correction, a tail term of eighth order, is found in closed form. A direct calculation in black-hole
perturbation theory confirms both.}

\keywords{Black Holes, Classical Theories of Gravity}

\begin{document}
\maketitle
\flushbottom

\section{Introduction}\label{sec:intro}

A black hole that passes another body absorbs energy from its tidal field. At large impact parameter $b$ the
increase of the hole's mass $M$ is known for every velocity of the passer, of mass $m$ and Lorentz factor
$\gamma$ \cite{GoldbergerRothstein2020b,JonesRuf2024,CiprianiEtAl2026}:
\begin{equation}\label{eq:pm}
\Delta E=\frac{5\pi}{16}\,\frac{G^7m^2M^6}{c^{12}b^7}\,\sqrt{\gamma^2-1}\,\bigl(21\gamma^4-14\gamma^2+1\bigr).
\end{equation}
This is the leading term of the absorbed energy in the post-Minkowskian expansion, in which the motion is
expanded in $G$ at fixed velocity. It holds while the tide changes slowly on the scale of the hole. The tide of a
fast body lasts a time $b/\gamma c$, so eq.~\eqref{eq:pm} fails when $\gamma$ approaches $bc^2/GM$, where a
partial resummation of the expansion is expected to be needed \cite{CiprianiEtAl2026}. In the limit of infinite
$\gamma$ at fixed momentum the field of the passer is an impulsive plane-fronted wave, the gravitational shock
wave of Aichelburg and Sexl \cite{AichelburgSexl1971,DrayTHooft1985}.

Under such a wave a localized test body in a stationary state gains an energy fixed by the null energy that
crosses the front
\cite{CameraPaper}. Since the averaged null energy along a complete null ray is non-negative in causal unitary
theories \cite{FaulknerEtAl2016,HartmanKunduTajdini2017}, the energies left by fronts of successive multipole
degree obey a chain of moment inequalities. This positivity acts across the front and compares responses of
successive degrees. It is distinct from positivity in frequency at a single degree, which follows from
passivity \cite{ApostolidisEtAl2026,KehagiasRiotto2026} and which a non-spinning black hole satisfies.

In this paper we prove the energy formula for minimally coupled test matter and draw three consequences from it.

The first is a sum rule for the cross-section $\sigma(\omega)$ of any such body for gravitational waves,
eq.~\eqref{eq:sumrule}: integrated over frequency with the weight $\omega^{-2}$, the cross-section is fixed by
the inertia of the body alone, whatever binds it and at any internal speed. With the positivity of the null
energy it gives a bound on what a body of given mass and size can absorb, eq.~\eqref{eq:bound}.

The second is the ordering of the responses, eq.~\eqref{eq:pos}. We evaluate the same energies for a
Schwarzschild black hole and, with the front travelling along the spin axis, for a Kerr black hole. Both break
the ordering. Absorbing and reflecting surfaces, outside a hole and in flat space, show that this needs neither a
horizon nor strong gravity.

The third concerns the passer. In the probe limit, $m\ll M$, the same sums give the energy a Schwarzschild
black hole absorbs from an ultrarelativistic body at every value of
\begin{equation}\label{eq:xc}
x_c=\frac{\gamma GM}{bc^2},
\end{equation}
the ratio of the light-crossing time of the hole to the duration of the tide. The result, eq.~\eqref{eq:cross},
is the limit of large $\gamma$ at fixed $x_c$. Expanded in $x_c$ it supplies, at each order in $G$ and at
leading order in $m/M$, the term of the absorbed energy that grows fastest with $\gamma$. The first term is the large-$\gamma$ limit of
eq.~\eqref{eq:pm}, of order $G^7\gamma^5$. The second, of order $G^8\gamma^6$, is a tail term with the
coefficient $32768/105$, eq.~\eqref{eq:G8}, and at finite $\gamma$ the tail gives the closed form of
eq.~\eqref{eq:tailfull}. For $x_c$ between about $0.03$ and $1$ the absorbed energy is more than twice eq.~\eqref{eq:pm},
and the factor reaches $59$; for $x_c\gg1$ it tends to a law in $b^{-4}$, eq.~\eqref{eq:b4}. A direct
calculation in black-hole perturbation theory, with the passer on a geodesic of the Schwarzschild metric,
confirms the crossover to a few parts in ten thousand. It also gives the coefficient of the next order in
$GM/bc^2$ at seven values of $\gamma$, which the tail term reproduces from $\gamma=10$ upward.

Section~\ref{sec:front} states and proves the energy formula and defines the moments. Section~\ref{sec:waves}
resolves a front into spherical waves and obtains the sum rule and the bound. Section~\ref{sec:holes} treats the
Schwarzschild and Kerr holes, and section~\ref{sec:surfaces} the surfaces. Section~\ref{sec:passer} treats the
fast passer, and section~\ref{sec:direct} the direct calculation. Section~\ref{sec:discussion} states what the
results mean and what is open. The appendices give the weights of the spherical and spheroidal waves and the
numerical methods. We keep $G$ and $c$ explicit, write $r_s=2GM/c^2$, and give stress tensors in units of
energy density.

\section{Matter under an impulsive front}\label{sec:front}

\subsection{The energy formula}

The impulsive plane-fronted wave has metric
\begin{equation}\label{eq:metric}
\dd s^2=-\dd u\,\dd v+H(\mathbf x_\perp)\,\delta(u)\,\dd u^2+\dd\mathbf x_\perp^2 ,
\end{equation}
with $u=ct-z$ and $v=ct+z$, a vacuum solution when $\nabla_\perp^2 H=0$. We show that a localized test body
crossing this front changes its energy by
\begin{equation}\label{eq:exact}
\Delta E=\frac{c}{2}\int \partial_i H\,\cP_i\,\dd^2x_\perp+\frac{1}{8}\int |\nabla H|^2\,\cN\,\dd^2x_\perp ,
\end{equation}
where
\begin{equation}\label{eq:NP}
\cN(\mathbf x_\perp)=2\int T_{vv}\,\dd v=\int T_{\mu\nu}k^\mu k^\nu\,\dd\lambda ,\qquad
\cP_i(\mathbf x_\perp)=-\frac1c\int T_{vi}\,\dd v .
\end{equation}
Here $\cN$ is the null energy crossing the front along the ray at $\mathbf x_\perp$, with $k=\partial_{ct}+\partial_z$
and affine parameter $\lambda=v/2$, and $\cP_i$ is the transverse momentum crossing it.
Equation~\eqref{eq:exact} is exact to all orders in $H$ and uses no model of the matter.

The first term can be written with the null energy as well. Let $\cN$ be taken on the null plane of given $u$
in the flat region before the front. The conservation law there gives $\partial_i\cP_i=-c^{-1}\partial_u\cN$,
and after an integration by parts
\begin{equation}\label{eq:odd}
\frac{c}{2}\int \partial_i H\,\cP_i\,\dd^2x_\perp=\frac12\int H\,\partial_u\cN\,\dd^2x_\perp .
\end{equation}
The change of energy is thus fixed by the null energy on the front and by its rate of change from one null
plane to the next. For a body in a stationary state the first term vanishes.

The hypotheses are these. The body is test matter, whose own gravity is neglected. It is minimally coupled to
the metric. It is localized, so that nothing escapes along the front. Its stresses are bounded at the front,
which excludes rigid and acausal media. For quantum matter the same steps apply to the expectation value of the
stress tensor wherever it is conserved and bounded at the front. For exact plane waves ($\ell=2$ below) the
absence of particle creation and of vacuum polarization is known \cite{Gibbons1975}, and the result agrees with
the action of the generator $\int H\,\cN\,\dd^2x_\perp$ of null translations
\cite{CasiniTesteTorroba2017,CordovaShao2018}.

\subsection{Proof}\label{sec:proof}

Let $T^{\mu\nu}$ be the conserved stress tensor of the body, with $x^0=ct$. The proof has three steps.

\paragraph{Continuous coordinates.} Following Penrose \cite{Penrose1972} (for arbitrary $H$, ref.~\cite{KunzingerSteinbauer1999}), take
coordinates $(u,v,x^i)$ that are flat for $u<0$ and related to flat inertial coordinates
$(\hat u,\hat v,\hat x^i)$ for $u>0$ by
\begin{equation}\label{eq:penrose}
\hat u=u,\qquad \hat x^i=x^i+\frac{u}{2}\,\partial_i H(\mathbf x_\perp),\qquad
\hat v=v+H(\mathbf x_\perp)+\frac{u}{4}\,|\nabla H|^2 .
\end{equation}
The metric is then $\dd s^2=-\dd u\,\dd v+g_{ij}\,\dd x^i\dd x^j$ with
\begin{equation}
g_{ij}=\delta_{ij}+u\,\Theta(u)\,\partial_i\partial_j H+\frac{u^2}{4}\,\Theta(u)\,\partial_i\partial_k H\,\partial_j\partial_k H ,
\end{equation}
up to the first caustic at some $u_c>0$. At $u=0$ it equals the flat metric on both sides and only
$\partial_u g_{ij}$ jumps, so the Christoffel symbols have a step and no $\delta(u)$.

\paragraph{Conservation across the front.} In these coordinates
\begin{equation}
\partial_u T^u{}_\nu+\partial_v T^v{}_\nu+\partial_i T^i{}_\nu+\Gamma^\mu_{\mu\lambda}T^\lambda{}_\nu-\Gamma^\lambda_{\mu\nu}T^\mu{}_\lambda=0 .
\end{equation}
For minimally coupled matter with $T^{\mu\nu}$ bounded near $u=0$, the integral over $-\epsilon<u<\epsilon$ of
every term but the first vanishes as $\epsilon\to0$; where the body has a sharp edge this holds for the terms as
distributions in $v$ and $\mathbf x_\perp$. What remains is $[T^u{}_\nu]=0$ across the front.
Since $g^{uv}=-2$ and $g^{uu}=g^{ui}=0$ at $u=0$, $T^u{}_\nu=-2T_{v\nu}$, and so
\begin{equation}
[T_{v\nu}]=0 .
\end{equation}
The fluxes through the front are continuous in the continuous coordinates. This is where the hypotheses enter:
a coupling to the curvature would put a $\delta(u)$ into the stress tensor itself, and a rigid body would answer
with unbounded stresses.

\paragraph{Energy in the inertial frame.} Inverting eq.~\eqref{eq:penrose} to first order in $\hat u$ gives
$x^i=\hat x^i-(\hat u/2)\,\partial_i H$ and $v=\hat v-H+(\hat u/4)\,|\nabla H|^2$, with $H$ at
$\hat{\mathbf x}_\perp$. On $u=0^+$ the tensor law gives
\begin{equation}\label{eq:Tjump}
T_{\hat v\hat v}=T_{vv},\qquad T_{\hat v\hat u}=T_{vu}-\frac{1}{2}\,\partial_i H\,T_{vi}+\frac{1}{4}\,|\nabla H|^2\, T_{vv}.
\end{equation}
In flat space the energy that crosses a surface of constant $u$ is $E=\int(T_{vu}+T_{vv})\,\dd v\,\dd^2x_\perp$.
For a localized body from which nothing escapes along the front, the energy after the front is the same
integral of the hatted components on $\hat u=0^+$, where the Jacobian
$\partial(\hat v,\hat{\mathbf x}_\perp)/\partial(v,\mathbf x_\perp)$ is one. Inserting eq.~\eqref{eq:Tjump} and
subtracting the energy before the front gives eq.~\eqref{eq:exact}. The energy is read on the surface
$u=0^+$, before any caustic, and is conserved afterwards in the flat region.

\paragraph{Checks.} For a free particle of energy $E$ and momentum $\mathbf p$,
$\cN=(E-cp_z)\,\delta^{(2)}(\mathbf x_\perp)$ and $\cP_i=p_i\,\delta^{(2)}(\mathbf x_\perp)$, and
eq.~\eqref{eq:exact} returns the geodesic result
$\tfrac12 c\,\mathbf p_\perp\!\cdot\!\nabla H+\tfrac18(E-cp_z)|\nabla H|^2$. For a vibrating string under
tension, where $\cN$ includes the tension, the energy summed over the string's modes agrees with
eq.~\eqref{eq:even} below to eight figures.

\subsection{Fronts of definite degree and the moments}

Reversing the wave, $H\to -H$, changes the sign of the first term in eq.~\eqref{eq:exact} and leaves the second.
With $E_\pm$ the energy after $\pm H$ and $E_0$ the energy before,
\begin{equation}\label{eq:even}
E_++E_--2E_0=\frac{1}{4}\int|\nabla H|^2\,\cN\,\dd^2x_\perp .
\end{equation}
For fronts of definite degree,
\begin{equation}
H_\ell=a_\ell\,\mathrm{Re}\,(x+iy)^\ell ,
\end{equation}
we have $|\nabla H_\ell|^2=a_\ell^2\ell^2s^{2\ell-2}$ with $s=|\mathbf x_\perp|$. The even part of the absorbed
energy, $W_\ell=\tfrac12(E_++E_--2E_0)$, is
\begin{equation}\label{eq:Wl}
W_\ell=\frac{a_\ell^2\ell^2}{8}\,N_{\ell-1},\qquad N_k=\int s^{2k}\,\cN(\mathbf s)\,\dd^2s .
\end{equation}
A front of degree $\ell$ therefore weighs the moment of order $\ell-1$ of the null energy about its axis. The
front of degree one is a null rotation, so $N_0=Mc^2$ holds for any isolated body at rest, a black hole
included. For a body in a stationary state the first term of eq.~\eqref{eq:exact} vanishes, by
eq.~\eqref{eq:odd}, and $W_\ell$ is the whole change of its energy.

When the averaged null energy condition $\cN\ge0$ holds along the front's rays
\cite{FaulknerEtAl2016,HartmanKunduTajdini2017}, the $N_k$ are the moments of a non-negative measure in $s^2$.
By the Cauchy--Schwarz inequality this requires
\begin{equation}\label{eq:pos}
R_k\equiv\frac{N_k^2}{N_{k-1}N_{k+1}}\le 1\qquad(k\ge1),
\end{equation}
together with the higher Hankel inequalities of the Stieltjes moment problem. At $k=1$, eq.~\eqref{eq:pos} reads
\begin{equation}\label{eq:massbound}
Mc^2\ge \frac{N_1^2}{N_2},
\end{equation}
a lower bound on the mass of a weakly gravitating body from its responses to the quadrupole and octupole fronts.

\subsection{Spherical bodies in equilibrium}

For a spherical body in static equilibrium, with energy density $\rho c^2$ and radial and tangential stresses
$p_r$ and $p_t$, the integrand of $\cN$ along the ray at distance $s$ from the centre is
\begin{equation}
T_{\mu\nu}k^\mu k^\nu=\rho c^2+T_{zz}=\rho c^2+p_t+(p_r-p_t)\,\frac{z^2}{r^2}.
\end{equation}
The equilibrium of test matter, $\partial_jT_{ij}=0$, is $p_r'+2(p_r-p_t)/r=0$. With it,
$(p_r-p_t)z^2/r^2=\tfrac12p_r-\tfrac12\partial_z(zp_r)$, and the last term integrates to zero along the ray.
Hence $\cN$ is the line projection of
\begin{equation}\label{eq:e}
e=\rho c^2+\tfrac12 p_r+p_t ,
\end{equation}
the density that a static spherical body presents to light in gravitational lensing \cite{FaberVisser2006}.
The mean of $s^{2k}$ over directions is $r^{2k}(2k)!!/(2k+1)!!$, so
\begin{equation}\label{eq:radial}
N_k=Mc^2\,\langle r^{2k}\rangle\,\frac{(2k)!!}{(2k+1)!!} ,
\end{equation}
where radial moments are weighted by $e$, and $\int e\,\dd^3x=Mc^2$ because the stresses of a body in
equilibrium integrate to zero. For slow matter $e=\rho c^2$. Because
$e=\tfrac12[\rho c^2+(\rho c^2+p_r+2p_t)]$, it is non-negative when $\rho\ge0$ and the strong energy condition
holds, whereas the dominant energy condition alone allows $e\ge-\tfrac12\rho c^2$. When $e\ge0$ the radial
moments obey their own chain,
$\langle r^{2k}\rangle^2\le\langle r^{2k-2}\rangle\langle r^{2k+2}\rangle$, which is stronger than
eq.~\eqref{eq:pos} and holds for fewer bodies (section~\ref{sec:holes}).

\section{The front in spherical waves}\label{sec:waves}

\subsection{The weights}

The curvature of eq.~\eqref{eq:metric} is $-\tfrac12\partial_i\partial_j H\,\delta(u)$, flat in frequency. At
angular frequency $\omega$ the front $H_\ell$ ($\ell\ge2$) is the transverse-traceless wave
\begin{equation}
h_{ij}\propto(x+iy)^{\ell-2}\,m_im_j\,e^{i\omega z/c},\qquad \mathbf m=\hat{\mathbf x}+i\hat{\mathbf y},
\end{equation}
a beam of helicity two carrying $\ell-2$ units of orbital angular momentum about its axis
\cite{BialynickiBirula2016}. Its content in spherical waves of degree $\ell'\ge\ell$ and azimuthal number $\ell$
follows from the spin-weighted harmonics at the pole (appendix~\ref{app:weights}):
\begin{equation}\label{eq:w}
w(\ell,\ell')=(2\ell'+1)\prod_{j=2}^{\ell-1}\bigl[\ell'(\ell'+1)-j(j+1)\bigr],
\end{equation}
shared equally by the two parities and independent of $\omega$. It vanishes for $\ell'<\ell$, equals $2\ell'+1$
for a plane wave ($\ell=2$), and in the ray limit reduces to the intensity $s^{2\ell-4}$ at impact parameter
$s=\ell'c/\omega$.

The profile $s^\ell$ grows with $s$, but each spherical wave carries finite energy and a body absorbs only those
that reach it. Moreover, plane waves of helicity two on a cone of half-angle $\alpha$ with angular momentum
$\ell$ have spherical-wave weights
\begin{equation}
(2\ell'+1)\,\bigl|d^{\,\ell'}_{\ell 2}(\alpha)\bigr|^2\;\to\;\Bigl(\frac{\alpha}{2}\Bigr)^{2\ell-4}\frac{w(\ell,\ell')}{[(\ell-2)!]^2}
\qquad(\alpha\to0),
\end{equation}
so eq.~\eqref{eq:w} is the limit of bounded beams.

\subsection{The moments as sums over channels}

Let a spherical body absorb the fraction $\Gamma_{\ell'}(\omega)$ of a spherical wave of degree $\ell'$, averaged
over the two parities. Across unit area per unit frequency the front $H_\ell$ carries the energy
\begin{equation}
\frac{c^5\,|\partial_i\partial_j H_\ell|^2}{32\pi^2 G\,\omega^2}
=\frac{c^5 a_\ell^2\,\ell^2(\ell-1)^2}{16\pi^2 G\,\omega^2}\,s^{2\ell-4} .
\end{equation}
Of $\int s^{2\ell-4}\,\dd^2s$, the body absorbs the part
$(\pi c^2/\omega^2)(c/\omega)^{2\ell-4}\sum_{\ell'}w(\ell,\ell')\,\Gamma_{\ell'}(\omega)$, which for $\ell=2$
is its absorption cross-section $\sigma(\omega)$. Equating the frequency integral to $W_\ell$ in
eq.~\eqref{eq:Wl} with $k=\ell-1$ gives
\begin{equation}\label{eq:Nk}
N_k=\frac{k^2 c^{2k+5}}{2\pi G}\int_0^\infty\frac{\dd\omega}{\omega^{2k+2}}
\sum_{\ell'\ge k+1}(2\ell'+1)\,\Gamma_{\ell'}(\omega)\prod_{j=2}^{k}\bigl[\ell'(\ell'+1)-j(j+1)\bigr].
\end{equation}
For slow matter only the electric-parity wave $\ell'=\ell$ contributes and eq.~\eqref{eq:Nk} reduces to the
multipole radiation formula \cite{Thorne1980}. Equation~\eqref{eq:Nk} is linear in the response. For matter it
expresses the moments of the null energy through the absorption in each channel. For a body that is not test
matter, such as a black hole, it defines the moments that test matter of the same response would have, and the
energies $W_\ell$ it absorbs from weak fronts.

\subsection{A sum rule and a bound for the cross-section}

At $k=1$, where $\sigma(\omega)=(\pi c^2/\omega^2)\sum_{\ell'}(2\ell'+1)\Gamma_{\ell'}(\omega)$,
eq.~\eqref{eq:Nk} becomes the sum rule
\begin{equation}\label{eq:sumrule}
\int_0^\infty\sigma(\omega)\,\frac{\dd\omega}{\omega^2}=\frac{2\pi^2 G}{c^5}\int s^2\,\cN(\mathbf s)\,\dd^2s .
\end{equation}
For slow matter the right-hand side is $2\pi^2 G I/c^3$, with $I$ the moment of inertia about the direction of
the wave. The integrated cross-section of each mode of an elastic body is set by its stiffness
\cite{Dyson1969,Lobo1995}. Summed over all modes with the weight $\omega^{-2}$, it is fixed by inertia alone, at
any internal speed. This is the counterpart of the Thomas--Reiche--Kuhn rule for light, in which the integrated
cross-section of an atom is fixed by the charge and mass of its electrons whatever binds them. The rule does
not need a sphere: $\sigma$ is then the cross-section for the direction and linear polarization of the wave.

One term must then be counted with it. A front of degree two can set a body that has no symmetry about its
direction turning as a whole, and the energy $E_{\rm rot}$ of that rotation is part of $W_2$ although it
belongs to no frequency above zero, as the recoil belongs to the front of degree one. With
$W_2=\tfrac12a_2^2N_1$, the integral over $\omega>0$ on the left of eq.~\eqref{eq:sumrule} then equals
$(2\pi^2G/c^5)\,(N_1-2E_{\rm rot}/a_2^2)$. For slow matter with the direction of the wave a principal axis, and
the polarization at an angle $\phi$ to the transverse principal axes $x$ and $y$,
\begin{equation}\label{eq:rot}
\int_{0^+}^\infty\sigma(\omega)\,\frac{\dd\omega}{\omega^2}=\frac{2\pi^2 G}{c^3}
\Bigl[I-\frac{(I_{yy}-I_{xx})^2}{I}\,\sin^22\phi\Bigr],
\end{equation}
with $I_{xx}$ and $I_{yy}$ the moments of inertia about those axes. The correction vanishes for a body with an
axis of symmetry along the wave, and for a polarization along the principal axes.

A resonant bar shows the rule at work. For a thin bar of length $L$ that lies across the wave and along its
polarization, $N_1=Mc^2L^2/12$, of which the longitudinal mode of $n$ half-waves, $n$ odd, holds the fraction
$96/\pi^4n^4$. With $\omega_n=n\pi v_b/L$, where $v_b$ is the speed of sound along the bar, this gives
\begin{equation}
\int\sigma\,\frac{\dd\omega}{2\pi}=\frac{8}{\pi}\,\frac{GMv_b^2}{c^3n^2}
\end{equation}
for the mode, the integrated cross-section of a resonant bar \cite{Aguiar2011}. Turned by $45^\circ$ about the
direction of the wave, the same bar is only set turning: by eq.~\eqref{eq:rot} it absorbs nothing at
$\omega>0$.

Since $\cN\ge0$, a body of mass $M$ that lies within a distance $R$ of the ray through its centre has
$N_1\le Mc^2R^2$, and therefore
\begin{equation}\label{eq:bound}
\int_0^\infty\sigma(\omega)\,\frac{\dd\omega}{\omega^2}\le\frac{2\pi^2 GMR^2}{c^3}
\end{equation}
whatever it is made of and whatever its shape, since the rotation only lowers the left-hand side. A detector
that responds in a narrow line at $\omega_0$ therefore has
\begin{equation}
\int\sigma\,\dd\omega\le\frac{2\pi^2GMR^2\omega_0^2}{c^3} ,
\end{equation}
and the fundamental mode of the bar has $0.33$ of this.

\subsection{The unweighted integral}

Beside eq.~\eqref{eq:sumrule} stands the unweighted integral. For a weakly gravitating viscoelastic body it is
fixed by the stiffness against sudden shear,
\begin{equation}\label{eq:unweighted}
\int_0^\infty\sigma\,\dd\omega=\frac{8\pi^2 G}{c^3}\int\mu_\infty\,\dd V\le 4\pi^2 r_s c\,\max\frac{v_s^2}{c^2} ,
\end{equation}
with $\mu_\infty=\rho v_s^2$ the shear modulus at high frequency and $v_s$ the speed of shear waves. Viscosity
absorbs the part $\mu_\infty-\mu_0$ that relaxes \cite{BaymPatilPethick2017,SrivastavaWidomPizzella2003} and
the elastic modes the static part $\mu_0$ \cite{Dyson1969}; a rule of the same form is known for a quantum Hall
fluid \cite{GolkarNguyenSon2016}. For a black hole $\sigma\to\pi b_c^2$ at high frequency, with
\begin{equation}
b_c=3\sqrt3\,\frac{GM}{c^2} ,
\end{equation}
and this integral diverges. The contrast returns in section~\ref{sec:surfaces}.

\subsection{A test on an elastic sphere}

Table~\ref{tab:sphere} tests the channel sum in eq.~\eqref{eq:Nk} on a uniform unstressed elastic sphere, for
which $\cN=\rho c^2$ per unit length while every individual $\Gamma_{\ell'}$ varies with retardation. Summing
over channels removes the dependence on the speed of sound up to $v_p=c$, where $v_p$ is the speed of
compressional waves. The same computation gives the unweighted integral of eq.~\eqref{eq:unweighted}: summed
over modes and over channels to $\ell'=13$, it is $0.992$ of $(8\pi^2G/c^3)\mu_\infty V$ for slow sound and
$0.95$ at $v_p=c$, where its terms are still falling.

\begin{table}[!htb]
\centering
\begin{tabular}{ccccc}
\toprule
front & $v_p/c$ & $\ell'_{\max}=\ell$ & $\ell'_{\max}=\ell+2$ & $\ell'_{\max}=13$ \\
\midrule
$\ell=2$ & $0.6$ & $0.944$ & $0.9976$ & $0.99998$ \\
$\ell=2$ & $1.0$ & $0.881$ & $0.9896$ & $0.99977$ \\
$\ell=3$ & $0.6$ & $0.853$ & $0.9894$ & $0.99983$ \\
$\ell=3$ & $1.0$ & $0.713$ & $0.9583$ & $0.99842$ \\
\bottomrule
\end{tabular}
\caption{Right-hand side of eq.~\eqref{eq:Nk} for a uniform elastic sphere with $v_p=\sqrt3\,v_s$, normalized
to its slow-sound value and summed over channels $\ell'\le\ell'_{\max}$.}\label{tab:sphere}
\end{table}

\section{Black holes}\label{sec:holes}

\subsection{The Schwarzschild hole}

For a Schwarzschild black hole both parities are absorbed alike, and $\Gamma_{\ell'}(\omega)$ is the
transmission of the Regge--Wheeler barrier \cite{ReggeWheeler1957,Page1976}. A weak front acts linearly, so
eq.~\eqref{eq:Nk} yields the absorbed energies expressed as the moments $N_k$ that test matter of the same
response would have. Table~\ref{tab:hole} lists them for $k\le 6$.

\begin{table}[!htb]
\centering
\begin{tabular}{cccc}
\toprule
$k$ & $N_k/Mc^2r_s^{2k}$ & $R_k$ & radial ratio \\
\midrule
1 & $2.8431$ & $0.4037$ & $0.4845$ \\
2 & $20.022$ & $1.0727$ & $1.1493$ \\
3 & $131.44$ & $1.0130$ & $1.0505$ \\
4 & $851.87$ & $1.0019$ & $1.0247$ \\
5 & $5510.2$ & $0.9989$ & $1.0143$ \\
6 & $3.5681\times10^{4}$ & $0.9980$ & $1.0091$ \\
\bottomrule
\end{tabular}
\caption{A Schwarzschild hole under fronts of degree $\ell=k+1$: the moments $N_k$ of eq.~\eqref{eq:Nk}, their
ratios $R_k=N_k^2/(N_{k-1}N_{k+1})$, and the corresponding ratios
$\langle r^{2k}\rangle^2/\langle r^{2k-2}\rangle\langle r^{2k+2}\rangle$ of the radial moments
$\langle r^{2k}\rangle=N_k(2k+1)!!/[(2k)!!\,Mc^2]$. Test matter requires $R_k\le1$ at every $k$; spherical
matter with $e\ge0$ in eq.~\eqref{eq:e} requires the same of the radial ratio.}\label{tab:hole}
\end{table}

The Schwarzschild hole breaks eq.~\eqref{eq:pos} at $k=2$, $3$ and $4$: $N_2^2$ exceeds $N_1N_3$ by $7\%$, and no
non-negative $\cN(\mathbf s)$ has these moments. At $k=1$ it obeys the mass bound of
eq.~\eqref{eq:massbound}, using $40\%$ of it, and by eq.~\eqref{eq:bound} matter with its $N_1$ would have to
reach $1.69\,r_s$ from the axis.

Its radial ratios exceed one at every $k\ge 2$ computed, which would also exclude spherical matter with
$e\ge0$. The radial condition is, however, not a condition on all matter. A ball of vacuum energy bounded by a
shell under pressure obeys both the dominant energy condition and eq.~\eqref{eq:pos}, since vacuum carries no
null energy, while breaking the radial inequalities at every $k$. Equation~\eqref{eq:pos} is therefore the
condition that holds for all test matter, and it is the one the hole breaks.

At large $k$ the sum in eq.~\eqref{eq:Nk} is dominated by $\ell'\sim k^{3/2}$, where $\Gamma_{\ell'}$ approaches a
step at $\omega=(\ell'+\tfrac12)c/b_c$. Then
\begin{equation}\label{eq:shell}
N_k\to\frac{9}{2\pi}\,Mc^2\,b_c^{2k}\,\frac{(2k)!!}{(2k+1)!!} ,
\end{equation}
which by eq.~\eqref{eq:radial} are the moments of a thin shell of mass $(9/2\pi)M=1.43\,M$ at radius $b_c$. The
computed $N_k$ reach $0.44$ of this asymptote at $k=1$ and $0.77$ at $k=6$. Read as a spherical body, the hole
behaves as a shell at its capture radius weighing more than $M$, with the excess compensated negatively inside.

\subsection{The Kerr hole struck along its axis}

\begin{figure}[!htb]
\centering
\includegraphics[width=0.62\textwidth]{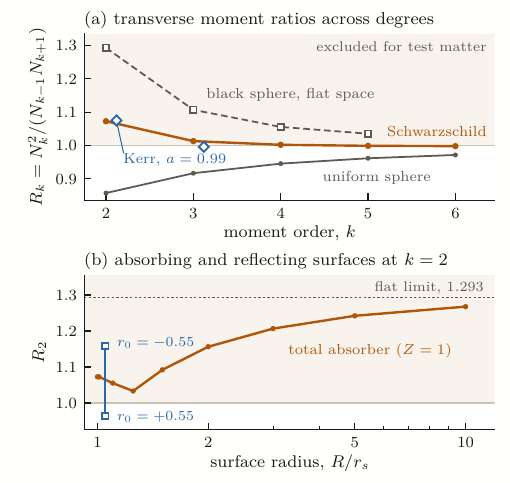}
\caption{(a) The ratios $R_k=N_k^2/(N_{k-1}N_{k+1})$ for $k=2$ to $6$. Test matter requires $R_k\le1$ (the
tinted region is excluded). Black sphere in flat space (squares, $k\le5$); Schwarzschild hole (filled circles);
Kerr hole at $a=0.99\,GM/c^2$ on its axis (diamonds, $k=2,3$, displaced to the right for clarity); a uniform
sphere of slow matter, for which $R_k=k(2k+5)/[(k+1)(2k+3)]$ exactly (grey). (b) $R_2$ for a total absorber
($Z=1$) at radius $R$ in the Schwarzschild exterior, which approaches the flat-space value $1.293$, and for the
odd-parity reflecting surfaces with $r_0=\pm 0.55$ at $R=1.05\,r_s$.}\label{fig:ratios}
\end{figure}

For a Kerr black hole of angular momentum $J$ struck by a front travelling along its spin axis, the real
profile $H_\ell$ carries both helicities equally, with azimuthal numbers $m=\pm\ell$ turning with and against the
hole. Only their sum is read by the front and only their sum is bound by eq.~\eqref{eq:pos}
(appendix~\ref{app:weights}). We quote the spin $a=J/Mc$ in units of $GM/c^2$. Table~\ref{tab:kerr} gives the
moments from the Teukolsky absorption probabilities \cite{Teukolsky1973,TeukolskyPress1974} at $a=0.5$, $0.7$,
$0.9$ and $0.99$, and figure~\ref{fig:ratios}(a) shows the ratios at $a=0.99$.

The moment $N_1$ falls slowly with the spin, from $2.843$ to $2.486$ in units of $Mc^2r_s^2$. It is the mean of
a co-rotating part, which falls to $0.661$ at $a=0.99$ as superradiance removes its low frequencies, and a
counter-rotating part, which rises to $4.310$. The Kerr hole breaks eq.~\eqref{eq:pos} at $k=2$ at every spin
computed, with $R_2$ between $1.055$ and $1.075$, while $R_3$ crosses one near $a=0.7$.

\begin{table}[!htb]
\centering
\begin{tabular}{ccccccccc}
\toprule
$a$ & $N_1$ & $N_2$ & $N_3$ & $N_4$ & $R_1$ & $R_2$ & $R_3$ & parts of $N_1$ \\
\midrule
$0$ & $2.843$ & $20.02$ & $131.4$ & $852$ & $0.404$ & $1.073$ & $1.013$ & $2.843$, $2.843$ \\
$0.5$ & $2.790$ & $20.20$ & $137.8$ & $935$ & $0.385$ & $1.062$ & $1.005$ & $1.940$, $3.640$ \\
$0.7$ & $2.729$ & $20.34$ & $143.7$ & $1016$ & $0.366$ & $1.055$ & $0.999$ & $1.528$, $3.929$ \\
$0.9$ & $2.613$ & $20.44$ & $151.4$ & $1127$ & $0.334$ & $1.056$ & $0.995$ & $1.027$, $4.199$ \\
$0.99$ & $2.486$ & $20.36$ & $155.1$ & $1186$ & $0.304$ & $1.075$ & $0.996$ & $0.661$, $4.310$ \\
\bottomrule
\end{tabular}
\caption{Kerr hole struck along its spin axis, spin $a$ in units of $GM/c^2$: $N_1\dots N_4$ in
$Mc^2 r_s^{2k}$, the ratios $R_1\dots R_3$, and the co- and counter-rotating parts of $N_1$, whose mean is
$N_1$.}\label{tab:kerr}
\end{table}

\section{Absorbing and reflecting surfaces}\label{sec:surfaces}

To see what the failure of eq.~\eqref{eq:pos} requires, we replace the hole by a sphere with a fixed impedance
on its surface.

\subsection{Definitions}

At radius $R>r_s$ in the Schwarzschild exterior the boundary condition
\begin{equation}\label{eq:bc}
\frac{\dd\psi}{\dd r_*}=-\frac{i\omega}{c}\,Z\,\psi\qquad(r=R)
\end{equation}
on the master function $\psi$, with $r_*$ the tortoise coordinate, defines a total absorber for $Z=1$ (both
parities averaged) and, for $Z=(1-r_0)/(1+r_0)$, a surface that reflects with amplitude $r_0$ at normal
incidence: near it $\psi\propto e^{-i\omega r_*/c}+r_0\,e^{i\omega r_*/c}$. The surfaces with $r_0\ne0$ are
computed in odd parity alone, where the condition fixes $r_0$ on the Regge--Wheeler variable at every frequency.
In flat space both parities have
\begin{equation}
\Gamma_{\ell'}(z)=\frac{4Z}{|u'+iZu|^2},\qquad u=z\,h_{\ell'}^{(1)}(z),\qquad z=\frac{\omega R}{c},
\end{equation}
so that $N_k=n_k\,c^4 R^{2k+1}/G$ with pure numbers $n_k$.

\subsection{A sphere of fixed impedance in flat space}

In flat space such a sphere breaks eq.~\eqref{eq:pos} at every impedance tried (table~\ref{tab:flat},
figure~\ref{fig:ratios}(a)). At $Z=0.01$, $1$ and $100$, which absorb $3.9\%$, $100\%$ and $3.9\%$ at normal
incidence, $R_2=1.317$, $1.293$ and $1.282$. For the black sphere, $Z=1$, the first six moments are
$n_1\dots n_6=0.2029$, $0.3605$, $0.4953$, $0.6149$, $0.7231$, $0.8214$, with
$R_2\dots R_5=1.2930$, $1.1069$, $1.0556$, $1.0353$.

\begin{table}[!htb]
\centering
\begin{tabular}{cccccc}
\toprule
$Z$ & $4Z/(1+Z)^2$ & $n_1$ & $R_2$ & $R_3$ & $R_4$ \\
\midrule
$0.01$ & $0.039$ & $0.00880$ & $1.3171$ & $1.1142$ & $1.0585$ \\
$0.1$ & $0.331$ & $0.07259$ & $1.3120$ & $1.1124$ & $1.0576$ \\
$0.25$ & $0.640$ & $0.13704$ & $1.3059$ & $1.1104$ & $1.0567$ \\
$1$ & $1.000$ & $0.20290$ & $1.2930$ & $1.1069$ & $1.0556$ \\
$4$ & $0.640$ & $0.12495$ & $1.2849$ & $1.1057$ & $1.0558$ \\
$10$ & $0.331$ & $0.06384$ & $1.2830$ & $1.1056$ & $1.0563$ \\
$100$ & $0.039$ & $0.00752$ & $1.2818$ & $1.1056$ & $1.0570$ \\
\bottomrule
\end{tabular}
\caption{Sphere of impedance $Z$ in flat space: the fraction absorbed at normal incidence, the first moment
$n_1=N_1 G/c^4R^3$, and the ratios $R_2$ to $R_4$.}\label{tab:flat}
\end{table}

\subsection{The absorber of ray optics}

The ray limit shows why the amount absorbed does not matter. Let a body absorb the fraction $\alpha$ of every
spherical wave with $\ell'+\tfrac12<\omega b/c$ and nothing else. Equation~\eqref{eq:Nk} then gives
$N_k=\alpha\,\nu_k\,c^4b^{2k+1}/G$ with
\begin{equation}\label{eq:nu}
\nu_k=\frac{k^2}{\pi(2k+1)}\sum_{L=k+3/2}^{\infty}\frac{1}{L^2}\prod_{j=2}^{k}\Bigl[1-\frac{(j+\tfrac12)^2}{L^2}\Bigr],
\end{equation}
the sum running over half-integers. The first is $\nu_1=(\pi^2/2-40/9)/3\pi=0.05203$, and
$\nu_2,\nu_3,\nu_4=0.06548$, $0.06921$, $0.06957$. The ratios do not contain $\alpha$:
\begin{equation}
R_2\dots R_8=1.190,\ 1.052,\ 1.020,\ 1.008,\ 1.004,\ 1.001,\ 1.0002,
\end{equation}
and $R_k<1$ from $k=9$. An absorber that takes a fixed share of everything that strikes it, at all frequencies,
breaks the ordering at the low degrees however small the share.

\subsection{Surfaces outside a hole}

A total absorber ($Z=1$) at radius $R$ in the Schwarzschild exterior breaks eq.~\eqref{eq:pos} at every radius
computed (table~\ref{tab:abs}, figure~\ref{fig:ratios}(b)). Close to the horizon it returns the ratios of the hole:
at $R=1.00001\,r_s$ both parities do so to five figures. Far from it $R_2$ rises toward the flat-space value
$1.293$, with $R_2=1.156$, $1.242$ and $1.268$ at $R/r_s=2$, $5$ and $10$. Between $R=1.1$ and $1.5\,r_s$ the
ratios pass through a shallow minimum, and at $R=1.25\,r_s$ the ratio $R_3$ falls just below one while $R_2$
stays above. The two parities taken alone behave alike: at $R=2\,r_s$ the odd parity gives $R_2=1.187$ and the
even $1.128$. The failure therefore needs neither a horizon, nor a light ring, nor strong gravity.

The first ratio shows a second effect. Between $R=3$ and $5\,r_s$ the ratio $R_1$ passes one, and a larger
absorber breaks the mass bound of eq.~\eqref{eq:massbound} as well: its moments grow with its size while its
mass does not. In flat space $R_1=0.1142\,c^2R/GM$.

\begin{table}[!htb]
\centering
\begin{tabular}{cccccc}
\toprule
$R/r_s$ & $N_1$ & $N_2$ & $R_1$ & $R_2$ & $R_3$ \\
\midrule
$1.00001$ & $2.8431$ & $20.022$ & $0.4037$ & $1.0727$ & $1.0130$ \\
$1.01$ & $2.8438$ & $20.018$ & $0.4040$ & $1.0723$ & $1.0129$ \\
$1.1$ & $2.778$ & $19.45$ & $0.397$ & $1.055$ & $1.018$ \\
$1.25$ & $2.875$ & $18.48$ & $0.447$ & $1.033$ & $0.986$ \\
$1.5$ & $3.590$ & $23.65$ & $0.5450$ & $1.0920$ & $1.0085$ \\
$2$ & $6.325$ & $58.00$ & $0.6897$ & $1.1563$ & $1.0434$ \\
$3$ & $16.76$ & $301.0$ & $0.9331$ & $1.2068$ & $1.0711$ \\
$5$ & $65.11$ & $3040$ & $1.3946$ & $1.2423$ & $1.0885$ \\
$10$ & $459.2$ & $8.311\times10^4$ & $2.5368$ & $1.2678$ & $1.0988$ \\
\bottomrule
\end{tabular}
\caption{Total absorber ($Z=1$) at radius $R$ in the Schwarzschild exterior, both parities averaged: $N_1$ and
$N_2$ in $Mc^2 r_s^{2k}$ and the ratios $R_1$ to $R_3$.}\label{tab:abs}
\end{table}

Just outside the horizon, at $R=1.05\,r_s$, the ratio at $k=2$ of a partially reflecting surface in odd parity
falls on either side of one according to the phase of its reflection (table~\ref{tab:refl}). At $70\%$ normal
absorption, the reflection amplitude $r_0=+0.55$ gives $R_2=0.963$ and $r_0=-0.55$ gives $R_2=1.158$. The first
still has $R_3=1.005$. With $r_0>0$ the ratio $R_2$ falls through one between $r_0=0.4$ and $0.5$, and $R_3$
only near $r_0=0.6$, where its value $1.001$ lies within the uncertainty of the sums. The most reflecting
surface, $r_0=+0.80$, has both ratios clearly below one.

It does not pass the test, however. Table~\ref{tab:reflhigh} carries four of the surfaces to $k=6$. The surface
with $r_0=+0.80$, which absorbs $36\%$ at normal incidence, breaks the ordering at $k=4$ and $5$, with
$R_4=1.032$ and $R_5=1.020$; the surface with $r_0=+0.60$ does so as well. Reflection in phase moves the
failure to higher degree and does not remove it: each of the four surfaces breaks eq.~\eqref{eq:pos} at some
degree, and all return below one at $k=6$, as the hole does from $k=5$.

\begin{table}[!htb]
\centering
\begin{tabular}{cccccc}
\toprule
$r_0$ & $1-r_0^2$ & $N_1$ & $R_1$ & $R_2$ & $R_3$ \\
\midrule
$0$ & $1.00$ & $2.816$ & $0.397$ & $1.078$ & $1.018$ \\
$+0.20$ & $0.96$ & $2.805$ & $0.405$ & $1.045$ & $1.015$ \\
$+0.30$ & $0.91$ & $2.728$ & $0.401$ & $1.026$ & $1.013$ \\
$+0.40$ & $0.84$ & $2.603$ & $0.389$ & $1.004$ & $1.011$ \\
$+0.50$ & $0.75$ & $2.426$ & $0.372$ & $0.978$ & $1.008$ \\
$+0.55$ & $0.70$ & $2.318$ & $0.361$ & $0.963$ & $1.005$ \\
$+0.60$ & $0.64$ & $2.195$ & $0.348$ & $0.946$ & $1.001$ \\
$+0.80$ & $0.36$ & $1.532$ & $0.274$ & $0.860$ & $0.966$ \\
\midrule
$-0.20$ & $0.96$ & $2.641$ & $0.365$ & $1.108$ & $1.022$ \\
$-0.40$ & $0.84$ & $2.281$ & $0.308$ & $1.136$ & $1.030$ \\
$-0.55$ & $0.70$ & $1.887$ & $0.250$ & $1.158$ & $1.041$ \\
\bottomrule
\end{tabular}
\caption{Reflecting surface at $R=1.05\,r_s$, odd parity, with reflection amplitude $r_0$ at normal incidence:
the fraction absorbed there, $N_1$ in $Mc^2r_s^2$, and the ratios $R_1$ to $R_3$. The ratios are uncertain by
one or two units in the third decimal.}\label{tab:refl}
\end{table}

\begin{table}[!htb]
\centering
\begin{tabular}{cccccc}
\toprule
$r_0$ & $R_2$ & $R_3$ & $R_4$ & $R_5$ & $R_6$ \\
\midrule
$0$ & $1.078$ & $1.018$ & $1.000$ & $0.997$ & $0.998$ \\
$+0.60$ & $0.946$ & $1.001$ & $1.024$ & $1.010$ & $0.996$ \\
$+0.80$ & $0.859$ & $0.965$ & $1.032$ & $1.020$ & $0.999$ \\
$-0.55$ & $1.158$ & $1.041$ & $0.983$ & $0.983$ & $0.998$ \\
\bottomrule
\end{tabular}
\caption{Reflecting surfaces at $R=1.05\,r_s$, odd parity, carried to $k=6$ with sums to $\ell'=60$. The ratios
are uncertain by one unit in the third decimal, and agree with table~\ref{tab:refl} within its
uncertainty.}\label{tab:reflhigh}
\end{table}

We interpret these results as follows. Such surfaces, like a black hole, respond alike at all frequencies. The
bound on $\int_0^\infty\sigma\,\dd\omega$ in eq.~\eqref{eq:unweighted} denies this to the matter considered in
section~\ref{sec:waves}, whose response must fall off above the frequencies its stiffness allows.

\section{A fast passer}\label{sec:passer}

\subsection{The massless limit}

The impulsive front of a massless particle of momentum $p$ passing at impact parameter $\mathbf b$ is
\cite{AichelburgSexl1971}
\begin{equation}\label{eq:AS}
H=-\frac{8Gp}{c^3}\,\ln|\mathbf x_\perp-\mathbf b| ,
\end{equation}
which, expanded about the body, is a sum of fronts $H_\ell$ with $a_\ell=8Gp/(c^3\ell b^\ell)$. For a spherical body
the fronts of different degree do not interfere in eq.~\eqref{eq:exact}. By eq.~\eqref{eq:Wl}, the body absorbs
\begin{equation}\label{eq:massless}
\Delta E=\frac{8G^2p^2}{c^6}\sum_{k\ge1}\frac{N_k}{b^{2k+2}} ,
\end{equation}
besides its recoil energy, which is the term $k=0$ with $N_0=Mc^2$. For a Schwarzschild hole the series
converges for $b>b_c$, by eq.~\eqref{eq:shell}, and at large $b$
\begin{equation}\label{eq:b4}
\Delta E=\frac{8G^2p^2}{c^6b^4}\,N_1=91.0\,\frac{G^4M^3p^2}{c^8b^4} .
\end{equation}
The hole thus absorbs $2.84\,r_s^2/b^2$ of its recoil energy. In this limit absorption stands two powers of
$GM/bc^2$ below the recoil, where eq.~\eqref{eq:pm} puts it five below. For a Kerr hole of spin $a=0.99$ passed
parallel to its axis, the coefficient is $79.5$. Equation~\eqref{eq:massless} takes the path of the
passer as straight. We have not computed the effect of its bending on the terms with $k\ge2$, which are of the
order at which it could enter. For the quadrupole the direct calculation of
section~\ref{sec:direct}, on the exact geodesic, approaches eq.~\eqref{eq:cross} as $1/\gamma^2$ at fixed
$x_c\le0.2$ (table~\ref{tab:conv}), and so shows no correction of relative order $GM/bc^2$ there.

\subsection{A passer of finite Lorentz factor}

A passer of mass $m$ and Lorentz factor $\gamma\gg1$ spreads the same front over a time $b/\gamma c$. In
frequency its quadrupolar field acquires the factor
\begin{equation}
F(y)=\tfrac12\, y^2 K_2(y),\qquad y=\frac{\omega b}{\gamma c},
\end{equation}
which replaces $N_1$ in eq.~\eqref{eq:b4} by
\begin{equation}\label{eq:cross}
N_1(\gamma)=\frac{c^5}{2\pi^2 G}\int_0^\infty\sigma(\omega)\,F\!\left(\frac{\omega b}{\gamma c}\right)^{\!2}\frac{\dd\omega}{\omega^2} ,
\end{equation}
with $p=\gamma mc$. The factor $F$ tends to one at low frequency and cuts the spectrum off above
$\omega\simeq\gamma c/b$. Since the cross-section of the hole is appreciable for $\omega\gtrsim c^3/GM$, the
integral depends on the single variable $x_c$ of eq.~\eqref{eq:xc}.

When $x_c$ is small only $\ell'=2$ enters, with $\Gamma_2=(256/225)(GM\omega/c^3)^6$ \cite{Page1976}. Using
$\int_0^\infty y^6 K_2(y)^2\,\dd y=4725\pi^2/4096$ gives
\begin{equation}\label{eq:lead}
\Delta E=\frac{105\pi}{16}\,\gamma^5\,\frac{G^7m^2M^6}{c^{12}b^7} ,
\end{equation}
the large-$\gamma$ limit of eq.~\eqref{eq:pm}. At finite $\gamma$ and low frequency the hole absorbs at the rate
$(16G^5M^6/45c^{13})(\dot E_{ij}\dot E_{ij}+\dot B_{ij}\dot B_{ij})$ \cite{Poisson2004}, where $E_{ij}$ and
$B_{ij}$ are the electric and magnetic tides. For a uniformly moving mass the two parts give, in units of
$G^7m^2M^6/c^{12}b^7$,
\begin{equation}\label{eq:EB}
\begin{aligned}
\text{electric:}\quad&\frac{5\pi}{32}\sqrt{\gamma^2-1}\,\bigl(21\gamma^4-14\gamma^2+9\bigr) ,\\
\text{magnetic:}\quad&\frac{35\pi}{32}\,(\gamma^2-1)^{3/2}\bigl(3\gamma^2+1\bigr) ,
\end{aligned}
\end{equation}
which are the two parts given in ref.~\cite{GoldbergerRothstein2020b} and sum to eq.~\eqref{eq:pm}.

\subsection{The tail term}

\begin{figure}[!htb]
\centering
\includegraphics[width=0.62\textwidth]{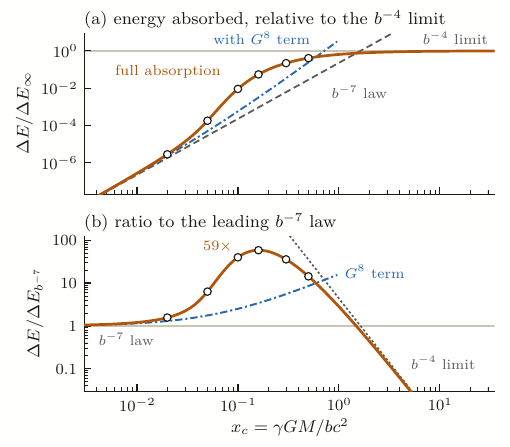}
\caption{Energy absorbed by a Schwarzschild hole from a passer with $\gamma\gg1$, against
$x_c=\gamma GM/bc^2$. (a) In units of the limit $\Delta E_\infty$ of eq.~\eqref{eq:b4}: eq.~\eqref{eq:cross}
(solid), the $b^{-7}$ law of eq.~\eqref{eq:lead} (dashed), and eq.~\eqref{eq:tail} with its $G^8$ term
(dash-dotted, drawn to $x_c=1$). (b) The same in units of the $b^{-7}$ law; the greatest excess is $59$ at
$x_c=0.16$, and the dotted line is $\Delta E_\infty$. Circles: the direct calculation of
section~\ref{sec:direct} at $\gamma=80$.}\label{fig:flyby}
\end{figure}

The first correction to eq.~\eqref{eq:lead} is linear in $x_c$. At low frequency $\Gamma_2$ carries the tail
factor $1+2\pi GM\omega/c^3$ \cite{PoissonSasaki1995} of a wave that arrives from infinity through the potential
$GM/r$, and the passer's tide is such a wave when $r_s\ll b/\gamma\ll b$. With
$\int_0^\infty y^7 K_2(y)^2\,\dd y=192/7$,
\begin{equation}\label{eq:tail}
\Delta E=\frac{105\pi}{16}\,\gamma^5\,\frac{G^7m^2M^6}{c^{12}b^7}
\Bigl[1+\frac{524288}{11025\,\pi}\,\frac{\gamma GM}{bc^2}+\dots\Bigr] ,
\end{equation}
which adds
\begin{equation}\label{eq:G8}
\frac{32768}{105}\,\gamma^6\,\frac{G^8 m^2 M^7}{c^{14}b^8}
\end{equation}
in the probe limit, at leading order in $1/\gamma$. The same weighting of the spectra of $\dot E_{ij}$ and
$\dot B_{ij}$ with $2\pi GM|\omega|/c^3$ can be carried out at any $\gamma$, and gives
\begin{equation}\label{eq:tailfull}
\Delta E_{\text{tail}}=\frac{G^8m^2M^7}{c^{14}b^8}\,(\gamma^2-1)\Bigl[\frac{32768}{105}\gamma^4-\frac{32768}{175}\gamma^2+\frac{2048}{175}\Bigr],
\end{equation}
whose leading term is eq.~\eqref{eq:G8}. For a slow passer the hole lies in the near zone of the tide and the
tail does not enter at this order, as in the horizon flux of a bound orbit \cite{MunnaEvansForseth2023}; other
terms of order $G^8$ are then present, and section~\ref{sec:direct} measures them.

\subsection{The crossover}

Figure~\ref{fig:flyby} and table~\ref{tab:cross} show $N_1(\gamma)$ across the crossover between
eqs.~\eqref{eq:lead} and~\eqref{eq:b4}. At $x_c=0.01$ the absorbed energy lies $21\%$ above
eq.~\eqref{eq:lead}, of which the term of eq.~\eqref{eq:tail} supplies $15$. The excess reaches a factor of $59$
at $x_c=0.16$ ($40$ at $x_c=0.1$). Above $x_c=1.5$ the absorbed energy lies below eq.~\eqref{eq:lead}, and it
tends to eq.~\eqref{eq:b4}, of which it has $96\%$ at $x_c=10$ and $99\%$ at $x_c=30$. The excess arises
because the transmission of the barrier rises far above its low-frequency law as the frequency approaches the
height of the barrier: at $GM\omega/c^3=0.3$ it is $0.055$ for $\ell'=2$, which is $66$ times that law. The
higher multipoles add to it. At $x_c=0.16$ the waves with $\ell'\ge3$ supply $4\%$ of the absorbed energy, at
$x_c=0.3$ they supply $13\%$, and at $x_c=0.5$, $22\%$.

\begin{table}[!htb]
\centering
\begin{tabular}{cccc}
\toprule
$x_c$ & $N_1(\gamma)/N_1$ & over eq.~\eqref{eq:lead} & over eq.~\eqref{eq:tail} \\
\midrule
$0.001$ & $2.30\times10^{-10}$ & $1.016$ & $1.0005$ \\
$0.003$ & $6.42\times10^{-9}$ & $1.050$ & $1.004$ \\
$0.01$ & $2.73\times10^{-7}$ & $1.205$ & $1.047$ \\
$0.03$ & $1.37\times10^{-5}$ & $2.237$ & $1.538$ \\
$0.1$ & $9.08\times10^{-3}$ & $40.08$ & $15.95$ \\
$0.3$ & $0.2194$ & $35.86$ & $6.47$ \\
$1$ & $0.6422$ & $2.834$ & $0.176$ \\
$3$ & $0.8639$ & $0.141$ & $0.003$ \\
$10$ & $0.9572$ & $0.0042$ & \\
$30$ & $0.9855$ & $0.0002$ & \\
\bottomrule
\end{tabular}
\caption{The crossover of eq.~\eqref{eq:cross} for a Schwarzschild hole: $N_1(\gamma)$ as a fraction of its
limit $N_1=2.8431\,Mc^2r_s^2$, and the absorbed energy in units of the $b^{-7}$ law of eq.~\eqref{eq:lead} and
of that law with its first correction, eq.~\eqref{eq:tail}.}\label{tab:cross}
\end{table}

These results hold to leading order in $1/\gamma$ and $r_s/b$ while the passer's own field is weak at the hole,
so eq.~\eqref{eq:b4} applies in the range
\begin{equation}
b\gg\frac{GM}{c^2},\qquad 1\ll\frac{\gamma GM}{bc^2}\ll\frac{M}{m} ,
\end{equation}
which is wide for a light passer. For a massless particle the last condition reads $Gp/bc^3\ll1$.

\section{A direct calculation in black-hole perturbation theory}\label{sec:direct}

We have tested eqs.~\eqref{eq:cross}, \eqref{eq:tail} and~\eqref{eq:tailfull} by a direct calculation in the
probe limit, which uses neither the impulsive front nor the factor $F$.

\subsection{Method}

In the probe limit the perturbation of the hole by a point mass on a geodesic obeys the Zerilli and
Regge--Wheeler equations in even and odd parity, with known sources for the Zerilli--Moncrief and
Cunningham--Price--Moncrief master functions \cite{HopperEvans2010}. For a geodesic of
energy $\gamma mc^2$ and impact parameter $b$, the amplitude sent into the horizon at frequency $\omega$ is the
integral over the orbit of the source against the homogeneous solution that is outgoing at infinity, divided by
the Wronskian $W$ of that solution and the one that is ingoing at the horizon. With each solution of unit
amplitude in its own limit, $|W|^2=4\omega^2/\Gamma_{\ell'}$ for $G=c=1$. The absorbed energy is the sum over
$\ell'$ and $m$ of the frequency integral of the flux, which is $(\ell'+2)!/[64\pi(\ell'-2)!]$ times the squared
rate of change of the master function \cite{HopperEvans2010}. The orbit integral was taken to a finite distance
by Gauss--Legendre panels and beyond it by its asymptotic series; it is stable to $10^{-11}$ when the junction
is moved. At $\gamma=3$ and $b=3000\,GM/c^2$ the two parities return the two parts of eq.~\eqref{eq:EB} times
$1.01443$ and $1.01440$, the excess being the next order in $GM/bc^2$.

\subsection{The coefficient of the next order}

For $\ell'=2$ and small $GM/bc^2$ the direct result is eq.~\eqref{eq:pm} times
\begin{equation}
1+C(\gamma)\,\frac{GM}{bc^2}+\dots
\end{equation}
Table~\ref{tab:direct} gives $C$ for the two parities and for their sum. It was fitted at the four impact
parameters with $\gamma GM/bc^2=2.5$, $5$, $10$ and $20\times10^{-4}$, to the form
$C+\epsilon\,(c_2+c_2'\ln\epsilon)$ with $\epsilon=GM/bc^2$; the same fit on the three largest impact
parameters, and a straight line through the two largest, differ from it by at most $2.3\times10^{-4}$ of $C$.
Beside it stands
the part that the tail supplies at the same $\gamma$, eq.~\eqref{eq:tailfull}, and its leading term
$15.137\,\gamma$, where $15.137=524288/11025\pi$.

\begin{table}[!htb]
\centering
\begin{tabular}{rccccc}
\toprule
$\gamma$ & electric & magnetic & total & eq.~\eqref{eq:tailfull} & eq.~\eqref{eq:tail} \\
\midrule
$1.5$ & $26.01$ & $25.50$ & $25.78$ & $17.58$ & $22.71$ \\
$2$ & $28.12$ & $27.76$ & $27.94$ & $26.72$ & $30.27$ \\
$3$ & $41.92$ & $41.82$ & $41.87$ & $43.15$ & $45.41$ \\
$5$ & $73.58$ & $73.57$ & $73.57$ & $74.36$ & $75.69$ \\
$10$ & $150.6$ & $150.6$ & $150.6$ & $150.7$ & $151.4$ \\
$20$ & $302.5$ & $302.5$ & $302.5$ & $302.4$ & $302.7$ \\
$40$ & $605.5$ & $605.5$ & $605.5$ & $605.3$ & $605.5$ \\
\bottomrule
\end{tabular}
\caption{The coefficient $C(\gamma)$ of $GM/bc^2$ in the energy absorbed at $\ell'=2$. Columns two to four: the
direct calculation, for the electric and magnetic parts in units of the corresponding part of
eq.~\eqref{eq:EB}, and for their sum in units of eq.~\eqref{eq:pm}. Column five: the tail of
eq.~\eqref{eq:tailfull} in units of eq.~\eqref{eq:pm}. Column six: the coefficient $15.137\,\gamma$ of
eq.~\eqref{eq:tail}. The direct
values are uncertain by $3\times10^{-4}$ of themselves.}\label{tab:direct}
\end{table}

From $\gamma=10$ upward the direct coefficient and the tail agree within a thousandth, and at $\gamma=20$ and
$40$ to three or four parts in ten thousand, which is the uncertainty of the fit. The coefficient $32768/105$
of eq.~\eqref{eq:G8} is confirmed to that accuracy.
At small $\gamma$ the two differ: at $\gamma=1.5$ the tail supplies $17.58$ of $25.78$, and at $\gamma=3$ it
exceeds the whole by $3\%$. The remainder is the part of order $G^8$ that is not a tail, and
table~\ref{tab:direct} measures it.

\subsection{The crossover at fixed \texorpdfstring{$x_c$}{xc}}

At fixed $x_c$ the direct result tends to eq.~\eqref{eq:cross} as $\gamma$ grows. Table~\ref{tab:conv} shows the
approach for $\ell'=2$ alone: for $x_c\le0.2$ the difference falls by a factor of four each time $\gamma$
doubles, that is as $1/\gamma^2$, and at $x_c=0.2$ it is $1.4\times10^{-5}$ at $\gamma=160$. At $\gamma=80$ and
$x_c=0.3$, $0.5$ and $1$, with the frequency integral converged, the differences are $1.1$, $1.5$ and
$1.6\times10^{-4}$.

\begin{table}[!htb]
\centering
\begin{tabular}{cccccc}
\toprule
$x_c$ & eq.~\eqref{eq:cross}, $\ell'=2$ & $\gamma=10$ & $20$ & $40$ & $80$ \\
\midrule
$0.005$ & $1.0884$ & $-4.8\times10^{-4}$ & $-1.1\times10^{-4}$ & $-2.6\times10^{-5}$ & $-6.3\times10^{-6}$ \\
$0.02$ & $1.5657$ & $-2.9\times10^{-3}$ & $-6.9\times10^{-4}$ & $-1.7\times10^{-4}$ & $-3.7\times10^{-5}$ \\
$0.05$ & $6.3373$ & $-1.3\times10^{-2}$ & $-3.2\times10^{-3}$ & $-8.1\times10^{-4}$ & $-2.0\times10^{-4}$ \\
$0.2$ & $51.356$ & $+2.9\times10^{-3}$ & $+8.5\times10^{-4}$ & $+2.1\times10^{-4}$ & $+5.3\times10^{-5}$ \\
\bottomrule
\end{tabular}
\caption{Approach of the direct calculation to eq.~\eqref{eq:cross} at fixed $x_c$, for $\ell'=2$ alone. Second
column: eq.~\eqref{eq:cross} in units of eq.~\eqref{eq:lead}. Other columns: the direct result in units of
eq.~\eqref{eq:pm}, divided by the second column, less one.}\label{tab:conv}
\end{table}

Table~\ref{tab:all} compares the sums over multipoles at $\gamma=80$, which are the circles of
figure~\ref{fig:flyby}. The two agree to $2\times10^{-4}$ or better for $x_c\le0.16$. At $x_c=0.3$ and $0.5$
the difference is $4$ and $6\times10^{-4}$; these sums used a frequency quadrature that is good to
$5\times10^{-4}$ there, so the agreement is as close as the computation can show. Multipole by multipole the
two agree as well: at $x_c=0.16$ the direct calculation gives $56.526$, $2.049$, $0.120$ and $0.008$ for
$\ell'=2$ to $5$, and eq.~\eqref{eq:cross} gives $56.526$, $2.047$, $0.119$ and $0.008$.

\begin{table}[!htb]
\centering
\begin{tabular}{ccccc}
\toprule
$x_c$ & $\ell'_{\max}$ & direct & eq.~\eqref{eq:cross} & difference \\
\midrule
$0.02$ & $4$ & $1.5657$ & $1.5658$ & $-4\times10^{-5}$ \\
$0.05$ & $4$ & $6.3374$ & $6.3387$ & $-2\times10^{-4}$ \\
$0.1$ & $6$ & $40.077$ & $40.081$ & $-1\times10^{-4}$ \\
$0.16$ & $6$ & $58.704$ & $58.701$ & $+6\times10^{-5}$ \\
$0.3$ & $6$ & $35.865$ & $35.851$ & $+4\times10^{-4}$ \\
$0.5$ & $8$ & $14.395$ & $14.387$ & $+6\times10^{-4}$ \\
\bottomrule
\end{tabular}
\caption{The absorbed energy summed over multipoles $\ell'\le\ell'_{\max}$ at $\gamma=80$: the direct calculation
in units of eq.~\eqref{eq:pm}, eq.~\eqref{eq:cross} in units of eq.~\eqref{eq:lead} with the same multipoles,
and their relative difference.}\label{tab:all}
\end{table}

Equation~\eqref{eq:cross} is thus the limit of large $\gamma$ at fixed $x_c$. Expanded in $x_c$, it supplies at
each order in $G$ the term that grows fastest with $\gamma$; eqs.~\eqref{eq:lead} and~\eqref{eq:G8} are the
first two.

\section{Discussion}\label{sec:discussion}

Under a plane-fronted wave, matter and a black hole are compared without a conversion between them: the same
fronts, and the same energies. For weakly gravitating matter those energies are the moments of the null energy
across the front. Their positivity is a theorem, and through eq.~\eqref{eq:bound} it limits what a body of given
mass and size can absorb.

A Schwarzschild hole breaks the ordering at the lowest degrees and resembles a shell at its capture radius at
high ones. A Kerr hole struck along its axis breaks it at $k=2$ at every spin computed. The surfaces show that
the failure needs neither a horizon nor strong gravity: every sphere of fixed impedance that we tried in flat
space breaks the ordering, as does the absorber of ray optics, and every reflecting surface that we carried to
$k=6$ breaks it at some degree. What these bodies share is a response that does not fall off with frequency.
The moments of eq.~\eqref{eq:Nk} are therefore a test, on the exterior response alone, of whether a body can be
made of weakly gravitating matter that obeys the averaged null energy condition. In every case computed the
test is failed by a body that absorbs at all frequencies, with or without a horizon; we have not proved that
such absorption must fail it.

For a Schwarzschild hole and at leading order in $m/M$, eq.~\eqref{eq:cross} sums, to all orders in $G$, the
terms of the post-Minkowskian expansion of the absorbed energy that grow fastest with $\gamma$. A calculation of that expansion beyond the order of
eq.~\eqref{eq:pm} must reproduce eq.~\eqref{eq:G8} in the probe limit and, at finite $\gamma$, the coefficients
of table~\ref{tab:direct}, of which eq.~\eqref{eq:tailfull} is the part due to the tail.

Several things remain open. Oblique incidence on a Kerr hole, and fronts beyond linear order acting on a hole,
have not been treated. For a star in general relativity the modes are damped by radiation and some are broad,
so the energy left in the body needs a definition before the moments can be computed. The passer has been
treated in the probe limit, and its own absorption and the corrections in $m/M$ are not included. The
reflecting surfaces have been computed in odd parity alone. The part of
the $G^8$ coefficient that is not a tail has been measured, not derived.

\acknowledgments

\paragraph{Data availability.} \sloppy The programs that produced the numerical results of this paper are openly
available, with their outputs, in the folder \texttt{letters} of the repository
\url{https://github.com/NeoVand/gravitational-camera}, which is archived at
\url{https://doi.org/10.5281/zenodo.24733200}.\par\fussy

\paragraph{Use of AI.} Claude Opus 5.5 and Claude Fable 5.2 (Anthropic) and Gemini 4 Neon (Google) were used as
research assistants under the author's direction, for drafting, derivations, numerical checks, the search of the
literature and code. The author takes responsibility for every statement in the paper.

\appendix

\section{Spherical and spheroidal weights}\label{app:weights}

On the sphere of directions $(\theta,\phi)$, a monochromatic component of $H_\ell$ ($\ell\ge2$) is an
$(\ell-2)$-fold transverse derivative of a plane wave at $\theta=0$. In spin-weighted spherical harmonics the
amplitude of the mode $\ell'\ge\ell$ follows from
$\lim_{\theta\to0}\theta^{-(\ell-2)}{}_{-2}Y_{\ell'\ell}(\theta,0)$, whose square is proportional to
$w(\ell,\ell')$ in eq.~\eqref{eq:w}.

For a Kerr hole struck along its axis, $H_\ell$ splits equally into a co-rotating part ($m=+\ell$, $\omega>0$)
and a counter-rotating part ($m=-\ell$, equivalent to $m=+\ell$ at $-\omega$). The angular modes are
spin-weighted spheroidal harmonics
\begin{equation}
{}_{-2}S_{\ell'\ell}(\theta;q)=\sum_{j\ge\ell} b^{\ell'\ell}_j(q)\,{}_{-2}Y_{j\ell} ,\qquad q=\pm\frac{a\omega}{c},
\end{equation}
with $a$ here a length \cite{Teukolsky1973}. With the phases of the ${}_{-2}Y_{j\ell}$ chosen so that all have
one sign as $\theta\to0^+$, the weights at the pole are
\begin{equation}
W(\ell,\ell';q)=\Biggl[\sum_{j\ge\ell} b^{\ell'\ell}_j(q)\sqrt{w(\ell,j)}\Biggr]^2 ,
\end{equation}
which reduce to $w(\ell,\ell')$ at $q=0$, and the moments are
\begin{equation}\label{eq:NkKerr}
N_k=\frac{k^2 c^{2k+5}}{4\pi G}\sum_{\pm}\sum_{\ell'\ge k+1}\int_0^\infty W\!\left(k+1,\ell';\pm\frac{a\omega}{c}\right)
\Gamma_{\ell',\pm(k+1)}(\omega)\,\frac{\dd\omega}{\omega^{2k+2}},
\end{equation}
with $\Gamma_{\ell',m}(\omega)<0$ in the superradiant band $0<\omega<m\Omega_H$ ($m>0$), where $\Omega_H$ is the
angular velocity of the horizon.

\section{Numerical methods}\label{app:numerics}

\paragraph{Elastic sphere.} Spheroidal and toroidal modes of the unstressed sphere were computed by finite
elements, and the coupling of each, channel by channel, to a standing transverse-traceless spherical wave of its
own frequency as a surface integral \cite{Dyson1969}.

\paragraph{Schwarzschild hole.} $\Gamma_{\ell'}(\omega)$ was obtained from the Regge--Wheeler equation, by series
at the horizon and at large radius joined by numerical integration, stable to $10^{-10}$. Sums ran to
$\ell'=50$. The terms beyond were taken from a fit of the terms with $\ell'\ge34$, divided by their leading
power of $\ell'+\tfrac12$, to a cubic in $(\ell'+\tfrac12)^{-2}$; this remainder is $3\%$ of $N_1$ and
$24\%$ of $N_6$. Different fits change $N_k$ for $k\le6$ by less than $10^{-7}$, and halving the grid in
frequency by at most $5\times10^{-6}$. A second computation, by
Taylor series, with the Zerilli equation \cite{Zerilli1970} beside the Regge--Wheeler one and sums to
$\ell'=150$, agrees to $2\times10^{-9}$ in $N_k$ for $k\le6$.

\paragraph{Surfaces.} The odd-parity equation was integrated outward from $r=R$ by a sixth-order Magnus method;
for even parity, Chandrasekhar's map \cite{Chandrasekhar1975} carries the condition of eq.~\eqref{eq:bc} on
the Zerilli function into a condition on the Regge--Wheeler function at $r=R$, which was integrated in the same
way. Sums ran to $\ell'=40$ ($120$ in flat space, $60$ for table~\ref{tab:reflhigh}), and the terms beyond were
taken from a fit to the computed terms, whose leading behaviour at large $\ell'$ is known.
Different fits of the rest change $R_1\dots R_3$ by at most $4\times10^{-5}$, and by $2\times10^{-3}$ at $R=1.1$
and $1.25\,r_s$ and for the reflecting surfaces, where the terms oscillate. An independent integration of the
reflecting boundary condition reproduces the transmission at the stated $Z=(1-r_0)/(1+r_0)$.

\paragraph{Kerr hole.} $\Gamma_{\ell',m}(\omega)$ came from the Sasaki--Nakamura equation
\cite{SasakiNakamura1982}, the horizon flux checked against that at infinity \cite{TeukolskyPress1974}, and the
weights $W$ from the angular equation in spherical harmonics, checked by direct integration to $10^{-6}$. Fits
beyond $\ell'=40$ differ by $3\times10^{-4}$.

\paragraph{Fast passer.} The frequency integral of section~\ref{sec:direct} was taken by Gauss--Legendre
quadrature in $y=\omega b/\gamma c$ on two panels, from $0$ to $6$ and from $6$ to $18$. With $48$ nodes on
the first panel it is good to $5\times10^{-4}$ for $x_c\ge0.3$; the values quoted for $\ell'=2$ at
$x_c=0.3$, $0.5$ and $1$ used $96$ and $144$ nodes, which agree to $2\times10^{-5}$. For $x_c\le0.2$ the
regular fall of the differences in table~\ref{tab:conv} shows that the quadrature error is below them.

\bibliographystyle{JHEP}
\bibliography{absorption}

\end{document}